\documentclass[runningheads]{llncs}
\usepackage{amsmath,amssymb,amsfonts}
\usepackage{algorithmic}
\usepackage{graphicx}
\usepackage{textcomp}
\usepackage{xcolor}
\usepackage{tikz}
\usepackage{cite}
\usepackage{booktabs}
\usepackage{listings}
\usepackage{amssymb}
\usepackage{amsfonts}
\usepackage{hyperref}
\hypersetup{
    colorlinks=true,
    linkcolor=blue,
    filecolor=magenta,      
    urlcolor=blue,
    pdftitle={Volume-Adaptive Machine Learning Framework for Dynamic Nurse Staffing in Emergency Department Surge Periods},
    pdfpagemode=FullScreen,
    }
\def\BibTeX{{\rm B\kern-.05em{\sc i\kern-.025em b}\kern-.08em
    T\kern-.1667em\lower.7ex\hbox{E}\kern-.125emX}}
\begin{document}

\title{Volume-Adaptive Machine Learning Framework for Dynamic Nurse Staffing in Emergency Department Surge Periods}

\author{Nitin Sikri}
\authorrunning{}
\institute{IET MJP Rohilkhand University \\
Bareilly, Uttar Pradesh\\
\email{nitinsikri23@gmail.com}}

\maketitle

\begin{abstract}
Emergency department operations face critical challenges in aligning nursing capacity with volatile patient volumes, particularly during unanticipated surge events. This study introduces a two-tier predictive analytics architecture that forecasts demand at both long-range (base) and short-notice (surge) decision points, enabling real-time staffing optimization. A machine learning–driven decision support tool was deployed over a four-month pilot in a high-volume adult ED, integrating live census data and historical patterns to generate actionable nurse staffing recommendations. The framework achieved a 34\% improvement in workload-staffing alignment and reduced hourly labor costs by \$162 while preserving patient throughput metrics, demonstrating that algorithmic surge staffing can simultaneously enhance cost efficiency and care continuity. The implementation infrastructure, evaluation protocol, and tradeoff analyses provide a replicable model for data-driven workforce management in acute care settings.
\end{abstract}

\keywords
{Emergency Department Staffing, Predictive Analytics, Machine Learning, Surge Capacity, Workforce Optimisation, Real-Time Decision Support, Healthcare Operations}

\section{Introduction}
Emergency departments (EDs) serve as the frontline of acute care delivery, yet they remain persistently challenged by overcrowding, prolonged wait times, and inefficient resource allocation. A primary contributor to these operational inefficiencies is the mismatch between nursing staffing levels and fluctuating patient demand. Overstaffing leads to unnecessary labor expenses, while understaffing exacerbates delays, increases left-without-being-seen (LWBS) rates, and heightens clinician burnout. Traditional staffing approaches rely on static templates based on historical averages, which fail to accommodate real-time variations in patient arrivals, acuity, and departmental congestion. This rigidity is especially problematic during unanticipated surge periods, where rapid adjustments in nursing capacity are required to maintain care quality and safety.

Recent advances in predictive analytics and machine learning offer promising pathways for transforming ED workforce management. Time-series forecasting, regression modeling, and ensemble methods have been applied to predict patient arrivals, occupancy, and resource needs. However, many existing models focus on single-point forecasts, neglecting the multi-stage nature of staffing decisions in clinical practice. Nurse scheduling typically involves two distinct planning horizons: a base stage, where core staff are scheduled weeks in advance, and a surge stage, where supplemental staff are deployed on shorter notice, often with incentive pay. A forecasting system that aligns with this two-tier decision structure can significantly enhance staffing precision and cost-effectiveness.

This paper presents the implementation and evaluation of a two-stage predictive staffing framework in a high-volume adult emergency department. The framework integrates a base-stage model that uses coarse historical data to set baseline staffing, and a surge-stage model that incorporates real-time ED census, weather forecasts, and recent arrival trends to refine staffing recommendations 24 hours before each shift. We developed a digital decision support tool using Google Apps Script and deployed it over a four-month pilot period, during which nursing leadership received daily email recommendations with embedded adherence tracking. The study employs a pre-post design to compare staffing efficiency, patient throughput, and operational costs before and after implementation. Results demonstrate a 34\% improvement in workload-staffing alignment, a \$162 reduction in hourly staffing costs, and stable patient throughput metrics, validating the potential of data-driven surge staffing to optimize ED operations without compromising care quality.

\section{Literature Review}
ED crowding and its consequences have been extensively documented in healthcare operations literature. Studies consistently link inadequate staffing to prolonged door-to-provider times, increased LWBS rates, and higher rates of adverse events. highlighted the negative impact of ED crowding on clinically oriented outcomes, emphasising the need for dynamic resource allocation. further established that decreased nursing staffing directly impairs ED throughput metrics, reinforcing the operational imperative for staffing agility\cite{Ortiz2025}.

Predictive modelling in emergency care has evolved from traditional time-series approaches to more sophisticated machine learning techniques. used forecasting models to predict ED crowding, while Boyle et al. applied regression models to forecast daily admissions. More recent studies have integrated external variables such as weather, temporal patterns, and syndromic surveillance data to improve prediction accuracy, demonstrating the utility of calendar variables and ambient temperature in forecasting patient volume. employed feature engineering with machine learning to enhance arrival predictions\cite{Yu2020}.

Despite these advancements, a critical gap remains between predictive accuracy and actionable staffing decisions. Most models are designed for forecasting at a fixed horizon, whereas nurse staffing requires sequential decisions at multiple time points introduced a two-stage prediction framework aligned with base and surge staffing decisions, showing that real-time information significantly improves forecast accuracy\cite{Joseph2023}. Their subsequent work integrated predictive analytics with prescriptive recommendations through mathematical optimisation, laying a theoretical foundation for adaptive staffing. However, before this study, no implementation of such a framework in a live ED setting had been rigorously evaluated for operational and cost outcomes\cite{Hu2025}.

The current study builds upon these foundations by deploying a two-stage machine learning framework in a real-world ED, measuring its impact on staffing efficiency, cost, and patient flow. By bridging the gap between predictive modelling and clinical operations, this work contributes a validated, scalable model for data-driven nurse staffing in dynamic healthcare environments\cite{Aslan2025}.

\section{Methodology}
\subsection{Study Setting and Design}
The study was conducted in a large academic adult emergency department with approximately 90,000 annual visits. The intervention involved implementing a two-stage predictive staffing system over a four-month pilot period (June–Sept-ember 2022). A pre-post design was employed, with a 57-day control phase (May–June 2022) representing traditional staffing practices and a 69-day experimental phase (June–September 2022) representing the prediction-driven approach. The study was approved by the institutional review board, and all data were de-identified for analysis\cite{Ivanov2021}.

\subsection{Two-Stage Predictive Framework}
The staffing framework operates across two temporal decision points:

\textbf{Base Stage (4–6 weeks before shift)}: A linear regression model forecasts patient volume using historical arrival patterns, day of week, and time of day. These predictions inform the baseline nurse schedule, which is fixed and posted in advance\cite{Gafni2023}.

\textbf{Surge Stage (24 hours before shift)}: An enhanced linear regression model integrates real-time data, including recent ED census, weather forecasts, and same-day arrival counts, to generate refined predictions. If surge-stage forecasts exceed base-stage projections, the system recommends additional nurses to be called in with incentive pay\cite{Tyler2024}.

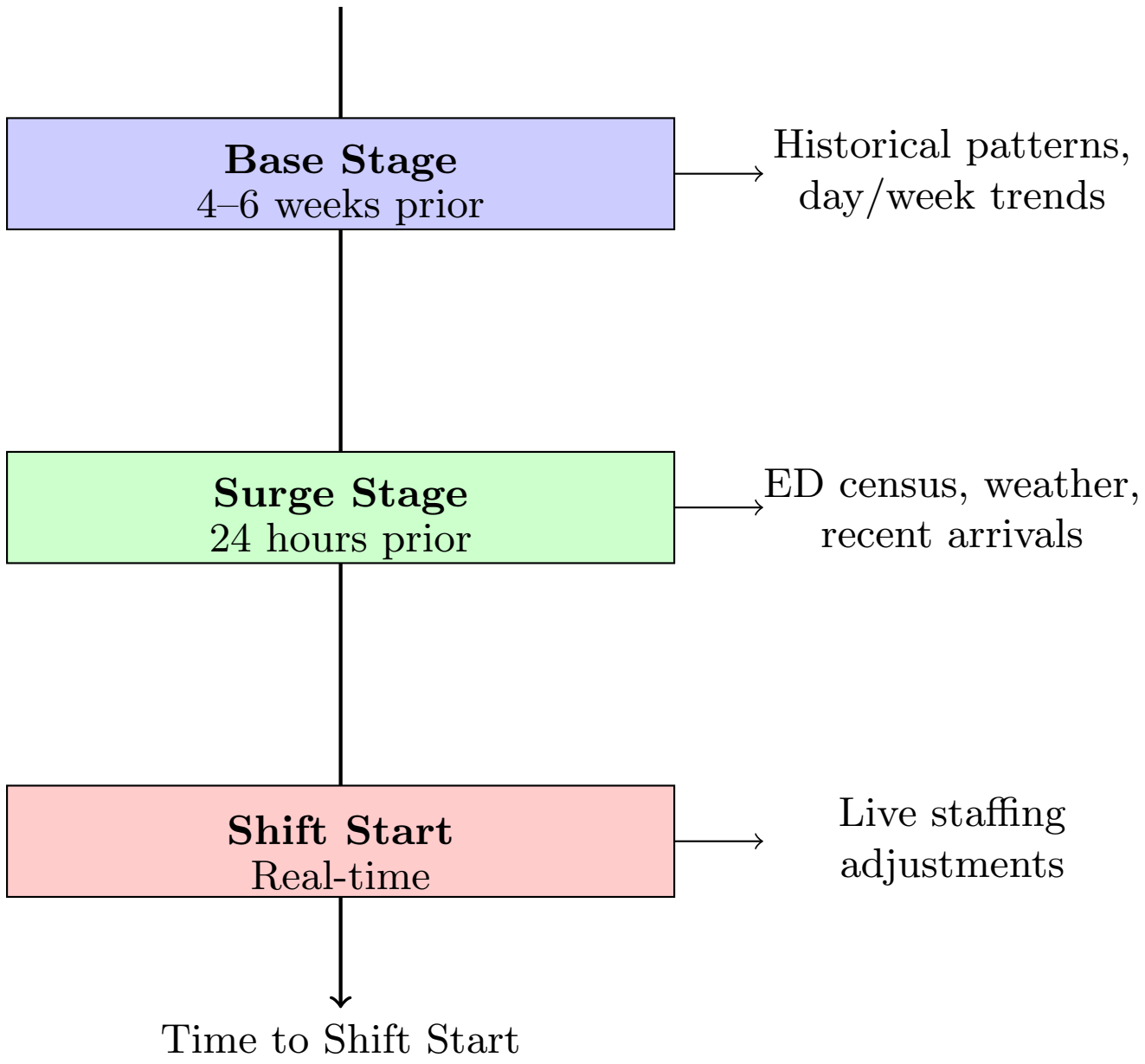
\begin{figure}[htbp]
\centering
\begin{tikzpicture}[scale=0.85]

% Vertical timeline
\draw[thick, ->] (0,0) -- (0,-9) node[below] {Time to Shift Start};

% ===== Base Stage =====
\draw[fill=blue!20] (-3,-1) rectangle (3,-2);
\node at (0,-1.4) {\textbf{Base Stage}};
\node at (0,-1.8) {4--6 weeks prior};

\node[align=center] at (5.5,-1.5)
  {Historical patterns,\\ day/week trends};
\draw[->] (3,-1.5) -- (3.8,-1.5);

% ===== Surge Stage =====
\draw[fill=green!20] (-3,-4) rectangle (3,-5);
\node at (0,-4.4) {\textbf{Surge Stage}};
\node at (0,-4.8) {24 hours prior};

\node[align=center] at (5.5,-4.5)
  {ED census, weather,\\ recent arrivals};
\draw[->] (3,-4.5) -- (3.8,-4.5);

% ===== Shift Start =====
\draw[fill=red!20] (-3,-7) rectangle (3,-8);
\node at (0,-7.4) {\textbf{Shift Start}};
\node at (0,-7.8) {Real-time};

\node[align=center] at (5.5,-7.5)
  {Live staffing\\ adjustments};
\draw[->] (3,-7.5) -- (3.8,-7.5);

\end{tikzpicture}
\caption{Two-stage predictive staffing timeline with corresponding data inputs at each decision point.}
\label{fig:timeline}
\end{figure}

Both models were trained on two years of historical data and validated using standard accuracy metrics (RMSE, MAPE). The surge-stage model reduced RMSE by 11.4\% and MAPE by 9.1\% compared to the base-stage model, demonstrating the value of real-time information\cite{Kim2024}. The complete two-stage predictive staffing timeline with corresponding data inputs at each decision point is illustrated in Fig.~\ref{fig:timeline}.

\subsection{Implementation Infrastructure}
A digital decision support tool was built using Google Apps Script. Each morning, the hospital informatics team uploaded recent arrival data, triggering an automated prediction pipeline. By 11 AM, nursing leadership received an email containing:

\begin{itemize}
\item Forecasted patient arrivals for the next day’s shifts (7 AM–7 PM, 11 AM–11 PM, 7 PM–7 AM)
\item Recommended nurse staffing levels for each shift
\item Hyperlinks to report adherence or deviation from recommendations
\end{itemize}

Nursing leaders used these recommendations to call in surge nurses as needed. Adherence tracking allowed for real-time monitoring of implementation fidelity and collection of deviation reasons.

\subsection{Evaluation Metrics}
The framework was evaluated across three domains:

\textbf{Staffing Efficiency}: Hourly staffing costs, surge nurse hours, alignment between workload and staffing (mean squared difference between census and staffing capacity)\cite{Shahbandegan2022}.

\textbf{Patient Throughput}: Door-to-evaluation time, active treatment time, boarding time, length of stay (LOS), LWBS rate.

\textbf{Operational Alignment}: Tradeoff curves between staffing costs and wait times/LWBS rates; regression analysis controlling for covariates such as patient volume, acuity, and temporal effects.

Statistical comparisons employed two-sample Kolmogorov–Smirnov tests for summary statistics and linear regression for adjusted analyses. All analyses were conducted at the hourly, shift, and daily levels.

\section{Results}
\subsection{Predictive Model Performance}
The base-stage linear regression model achieved a test RMSE of 11.261 and MAPE of 13.414\%. The surge-stage model, incorporating real-time data, improved to an RMSE of 9.973 and an MAPE of 12.126\%, representing an 11.4\% reduction in RMSE and a 9.1\% reduction in MAPE. These results confirm that near-term forecasting accuracy improves with richer, timely inputs, enabling more precise surge staffing decisions\cite{Asuquo2023}.

\subsection{Staffing and Throughput Outcomes}
Descriptive statistics for the control and experimental periods are summarised in Table~\ref{tab:summary}. Patient volume and demographics were comparable between phases. However, surge nursing hours decreased significantly from 10.01 to 7.51 per hour (\(p<0.001\)), while base staffing remained stable. Throughput metrics—treatment time, boarding time, LOS, and LWBS rate—showed no statistically significant differences, indicating maintained care quality. Average waiting time increased slightly from 0.49 to 0.55 hours (\(p=0.019\)), a marginal tradeoff against substantial cost savings\cite{Padthe2021}.

Staffing composition shifted during the experiment: the proportion of novice nurses increased, while expert nurses decreased. Reliance on regular/incentive staff rose from 73\% to 81\%, and travel nurse use fell from 27\% to 19\%, suggesting improved workforce stability.

\begin{table}[!t]
\centering
\caption{Summary statistics: control vs. experiment stages.}
\label{tab:summary}
\begin{tabular}{p{0.4\columnwidth}ccc}
\toprule
\textbf{Metric} & \textbf{Control} & \textbf{Experiment} & \textbf{P-value} \\
\midrule
Patients per day & 244.77 & 249.03 & 0.287 \\
Average age & 52.27 & 52.19 & 0.756 \\
Female patients & 54.55\% & 55.07\% & 0.993 \\
Base nursing hours/hour & 11.1 & 11.09 & 0.218 \\
Surge nursing hours/hour & 10.01 & 7.51 & <0.001 \\
Waiting time (hours) & 0.49 & 0.55 & 0.019 \\
Treatment time (hours) & 4.75 & 4.93 & 0.197 \\
Boarding time (hours) & 4.70 & 4.25 & 0.127 \\
Length of stay (hours) & 9.55 & 9.14 & 0.220 \\
LWBS rate & 0.10\% & 0.11\% & 0.910 \\
\bottomrule
\end{tabular}
\end{table}

\subsection{Workload-Staffing Alignment}
\begin{figure}[!t]
\centering
\begin{tikzpicture}[scale=0.75]

% Axes
\draw[->] (0,0) -- (10,0);
\draw[->] (0,0) -- (0,6);

% Bars
\draw[fill=blue!40]  (1,0) rectangle (3,5);
\draw[fill=green!40] (4,0) rectangle (6,3.2);
\draw[fill=red!40]   (7,0) rectangle (9,1.8);

% Values (above bars)
\node at (2,5.3) {\textbf{34\%}};
\node at (5,3.5) {\textbf{\$162/hr}};
\node at (8,2.1) {\textbf{2 min}};

% X-axis labels (wrapped)
\node at (2,-0.7) {\parbox{2.5cm}{\centering Workload--Staffing\\Alignment}};
\node at (5,-0.7) {\parbox{2.5cm}{\centering Cost\\Reduction}};
\node at (8,-0.7) {\parbox{3cm}{\centering Wait Time Increase\\per Missing Nurse}};

\end{tikzpicture}
\caption{Key outcomes of prediction-driven staffing: improved alignment, cost savings, and quantified impact of understaffing.}
\label{fig:alignment}
\end{figure}
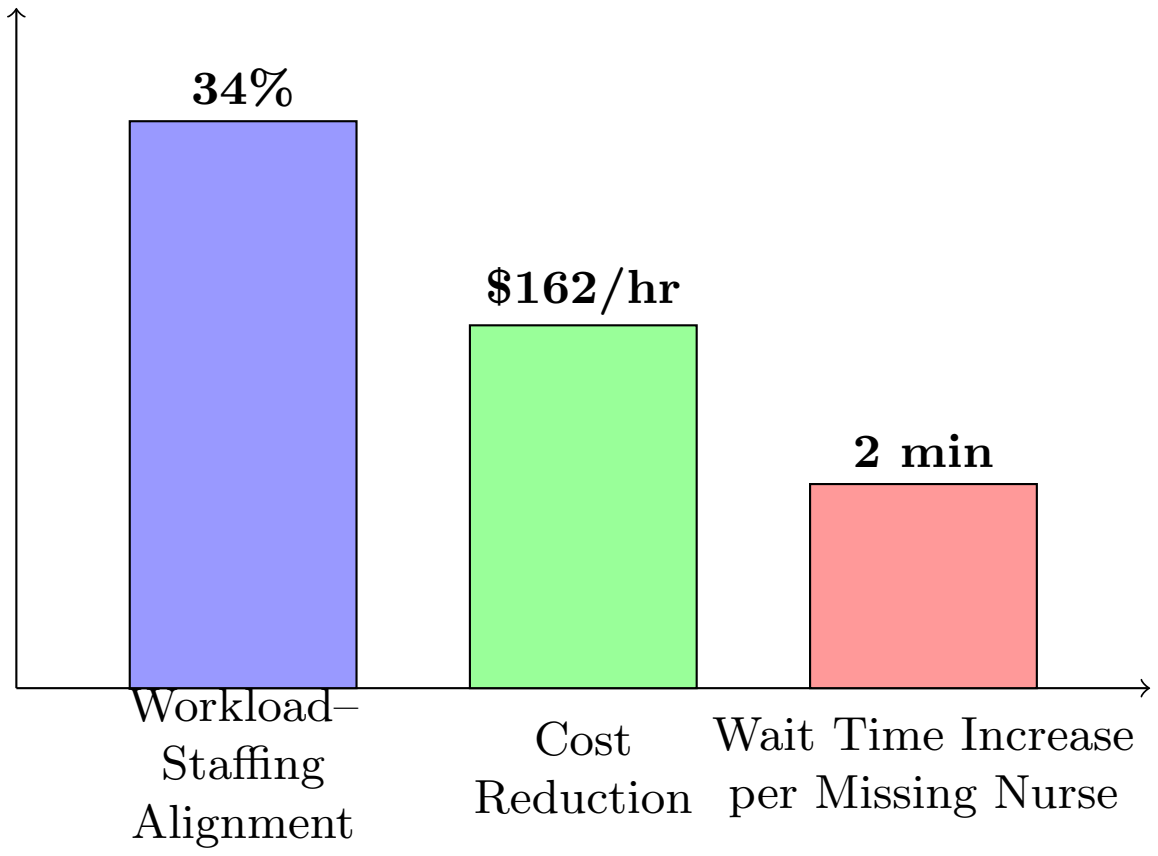

Time-series analysis revealed a 34.07\% reduction in the mean squared difference between ED census and staffing levels during the experimental phase (Fig~\ref{fig:alignment}). This indicates significantly improved real-time alignment of nursing capacity with patient care needs, a direct result of the prediction-driven surge adjustments.

\subsection{Cost Efficiency and Tradeoff Analysis}
\begin{figure}[!th]
\centering
\begin{tikzpicture}[scale=0.6]  % slightly smaller to prevent overlap
% Axes
\draw[->] (0,0) -- (10,0) node[right] {Staffing Cost};
\draw[->] (0,0) -- (0,6) node[above] {Waiting Time};
% Control points
\foreach \x/\y in {2/3.5, 3/3, 4/2.8, 5/2.5, 6/2.3, 7/2}
  \fill[red] (\x,\y) circle (0.1);
% Experiment points
\foreach \x/\y in {1.5/3, 2.5/2.7, 3.5/2.5, 4.5/2.2, 5.5/2, 6.5/1.8}
  \fill[blue] (\x,\y) circle (0.1);
% Curves
\draw[red, thick, dashed] (1.5,3.7) .. controls (4,3) and (6,2.5) .. (8,1.8);
\draw[blue, thick] (1,3.2) .. controls (3,2.8) and (5,2.2) .. (7.5,1.5);
% Legend
\draw[red, thick, dashed] (1,5.5) -- (2,5.5) node[right] {Control};
\draw[blue, thick] (4.5,5.5) -- (5.5,5.5) node[right] {Experiment};
\end{tikzpicture}
\caption{Prediction-driven staffing achieves lower waiting times at equivalent costs.}
\label{fig:tradeoff}
\end{figure}
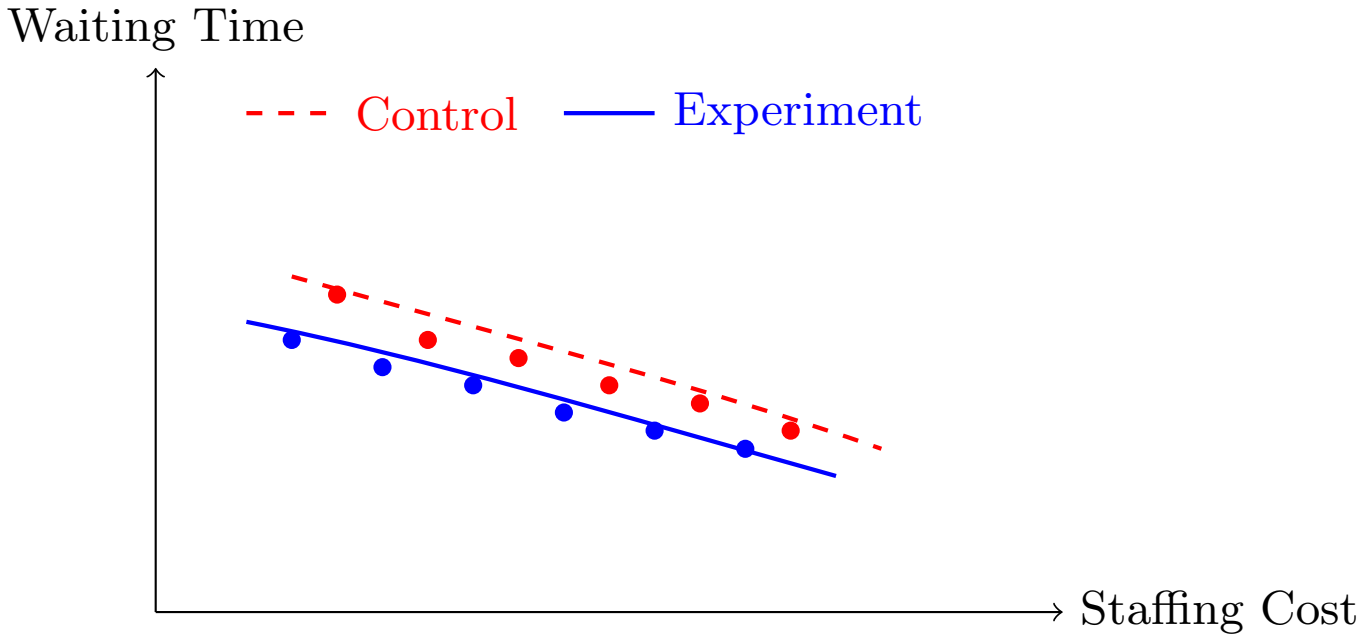

Linear regression controlling for patient volume, acuity, and temporal factors estimated that the experimental phase reduced hourly staffing costs by \$162.044 (\(p<0.001\)). Tradeoff curves (Fig. \ref{fig:tradeoff}) demonstrated that the prediction-driven framework achieved lower staffing costs for equivalent wait times and LWBS rates compared to traditional staffing, indicating superior cost-effectiveness.

\subsection{Deviation Analysis and Impact}
During the experimental phase, actual staffing deviated from recommendations by an average of –3.5 nurse-hours per hour, reflecting systematic understaffing primarily due to inability to fill surge slots. Regression analysis showed that each missing nurse per hour increased patient wait time by 2 minutes. When staffing fell more than 20\% below recommendations, wait times increased by an additional 2.3 minutes. These findings underscore the importance of adherence to recommended staffing levels to fully realize throughput benefits.

\section{Discussion}
\subsection{Operational Implications}
The implemented framework demonstrates that machine learning–driven staffing can significantly reduce labor costs without compromising patient throughput. The \$162 hourly cost saving translates to approximately \$1.4 million annually in a 24/7 ED, a substantial efficiency gain for budget-constrained departments. The shift toward core staff and reduced reliance on travel nurses further suggests improved workforce continuity and potential long-term retention benefits.

The 34\% improvement in workload-staffing alignment underscores the value of real-time predictive adjustments. By integrating live census and contextual data, the surge-stage model enables proactive rather than reactive staffing, smoothing operational peaks and valleys. This alignment not only enhances efficiency but may also reduce nurse burnout by preventing extreme understaffing during high-volume periods.

\subsection{Limitations and Implementation Challenges}
Several limitations merit consideration. First, the pre-post design lacks a concurrent control group, though temporal confounders were addressed via regression adjustment. Second, the pilot was conducted over a four-month summer period; seasonal variations in demand may affect generalizability. Third, adherence to recommendations was imperfect, with understaffing frequently due to short-notice nurse unavailability. This highlights a key implementation barrier: predictive accuracy alone is insufficient without adequate nurse supply and flexible incentive structures.

The study also reveals ethical and workforce considerations. Frequent short-notice surge calls may increase nurse stress and perceived unfairness if certain staff are repeatedly called upon. Transparent scheduling policies and equitable incentive distribution are essential to mitigate negative impacts on job satisfaction and burnout.

\subsection{Future Directions}
Future research should explore several avenues. First, extending the framework to other hospital units (e.g., ICUs, med-surg floors) could validate its transferability. Second, integrating more advanced machine learning models (e.g., gradient boosting, neural networks) may further improve forecast accuracy, though our preliminary tests showed limited gains over linear regression with the available feature set. Third, dynamic incentive pricing—where surge pay varies with lead time and demand urgency—could improve nurse responsiveness and fill rates.

Additionally, future implementations could incorporate patient acuity and nursing skill mix into recommendations, moving beyond volume-based staffing to competency-aware allocation. Longitudinal studies assessing the impact on nurse retention, burnout, and patient outcomes would provide a more holistic evaluation of the framework’s benefits and risks.

\section{Conclusion}
This study presents a validated, implementable framework for dynamic nurse staffing in emergency departments using a two-stage predictive analytics approach. By aligning machine learning forecasts with clinical decision timelines, the system enables real-time surge adjustments that reduce costs, improve staffing-workload alignment, and maintain patient throughput. The pilot demonstrates that data-driven staffing is not only theoretically sound but also operationally feasible and economically impactful. While challenges related to nurse availability and adherence persist, the framework offers a scalable model for health systems seeking to enhance workforce agility and financial sustainability without compromising care quality. Future work should focus on integrating acuity-based recommendations, optimizing incentive structures, and evaluating long-term effects on staff wellbeing and patient outcomes.

\end{document}